\documentclass[11pt,a4paper]{article}
\usepackage[T1]{fontenc}
\usepackage[utf8]{inputenc}
\usepackage{lmodern,amsmath,amssymb,bm,graphicx,booktabs}
\usepackage[margin=25mm]{geometry}
\usepackage{microtype}
\usepackage{flafter}
\usepackage[numbers,sort&compress]{natbib}
\usepackage[colorlinks=true,linkcolor=blue,citecolor=blue,urlcolor=blue]{hyperref}
\newcommand{\avg}[1]{\langle #1\rangle}
\newcommand{\n}{\mathbf n}
\newcommand{\vaxis}{\mathbf v}
\newcommand{\rvec}{\mathbf r}
\newcommand{\avec}{\boldsymbol\alpha}
\newcommand{\Lop}{\mathbf L}
\newcommand{\usp}{u_{\mathrm{sp}}}
\newcommand{\utc}{u_{\mathrm{tc}}}
\newcommand{\dtc}{d_{\mathrm{tc}}}
\newcommand{\Rtc}{R_{\mathrm{tc}}}
\newcommand{\uc}{u_{\mathrm c}^{\mathrm{var}}}
\newcommand{\lmax}{\ell_{\max}}
\title{Chirality-tuned tricriticality in helical product states of quantum directors}
\author{William de Castilho\\[3pt]\small Independent Author, S\~ao Paulo, SP, Brazil}
\date{October 26, 2026}
\begin{document}
\maketitle
\begin{abstract}
We investigate the zero-temperature onset of quadrupolar order in an even-angular-momentum quantum director model with chiral interactions on the simple cubic lattice. A single-helix product state with independent axial and transverse tensor amplitudes reduces the infinite-lattice variational problem to a self-consistent local rotor. Within this family the optimal helix lies along a body diagonal, with a pitch fixed by the ratio of chiral to aligning couplings. Nonlinear energy comparisons resolve first-order crossings above the singlet spinodal: at $D/J=1$, the crossing is at $U/J=0.672338$, whereas the spinodal is $0.615840$. An independent exact perturbative expansion yields a local tricritical criterion at $D/J=15\sqrt{1221}/91\simeq5.759804$ and $U/J=2528/1365\simeq1.852015$, with a positive sixth-order coefficient. The change in onset arises from the coupling between the rotating transverse tensor and a secondary uniform axial response, which a rigid uniaxial ansatz suppresses. Angular-cutoff convergence, independent operator constructions and optimization checks control numerical errors. Tensor Bragg weights and a large-$U$ correlation-energy expansion distinguish helical order from an induced local chiral response. The tricritical criterion applies to the stated variational family; competition with unrestricted textures and intersite entanglement remains open.
\end{abstract}

\section{Introduction}
Chiral interactions favor twisted orientational order, while quantum angular fluctuations can stabilize a disordered state. The competition raises two related questions: which spatial modulation is preferred, and how does its amplitude emerge as the interaction strengths are varied? Linear response identifies a candidate ordering mode and the loss of local stability of the disordered state. Determining whether ordering occurs at that instability or through an earlier first-order transition requires a nonlinear comparison of ordered and disordered energies.

Classical lattice models supply the orientational starting point. Lebwohl and Lasher studied a nearest-neighbor quadrupolar interaction on a simple cubic lattice and found a first-order thermal isotropic--nematic transition~\cite{lebwohl1972nematic}. Its head--tail symmetry makes a rank-two tensor, rather than a polar vector, the natural order parameter. Chirality introduces an additional distinction between a local molecular property and a collective twist: Harris, Kamien and Lubensky showed why a microscopic chiral measure and the handedness or pitch of a macroscopic cholesteric cannot be identified without an interaction model~\cite{harris1999chirality}. The chiral coupling below is consequently an effective model parameter.

Spinor bosons provide a separate quantum route to director physics. Demler and Zhou described spin-nematic and spin-singlet insulating states of spin-one bosons in optical lattices, with a parity constraint linking local particle number and angular momentum~\cite{demler2002spinor}. Imambekov, Lukin and Demler derived quadrupolarly coupled rotors and used a product wavefunction to study the singlet--nematic transition~\cite{imambekov2003spin}. These works establish the nonchiral rotor and first-order singlet--nematic behavior as precedents. Barnett, Sau and Das Sarma obtained a rotor representation of an antiferromagnetic spinor condensate in a single spatial mode~\cite{barnett2010rotors}; the broader distinction between mean-field and many-body spinor states is reviewed by Kawaguchi and Ueda~\cite{kawaguchi2012spinor}. These mappings motivate the local Hilbert space, but do not derive the chiral intersite interaction used here.

Nematic ordering also depends on the perturbation and lattice geometry. Zhou \textit{et al.}\ studied Zeeman-field-induced nematic order and magnon condensation in bipartite optical lattices~\cite{zhou2004magnetically}. Gregor, Huse and Sondhi found fluctuation-induced nematic order in an antiferromagnetic pyrochlore rotor model~\cite{gregor2006nematic}. Their fields, interactions and ordering mechanisms differ from the present chiral quadrupolar model. On the chiral side, Nascimento, Petri and Salinas studied classical planar nematic clock models on recursive lattices~\cite{nascimento2019modulated}. The author's earlier classical study extended discrete orientational approximations to a three-dimensional cholesteric model on a recursive lattice~\cite{decastilho2026modulated}. Whitsitt, Samajdar and Sachdev introduced an anisotropic planar quantum-rotor representation of the one-dimensional chiral clock model~\cite{whitsitt2018chiral}. None of these model-specific results fixes the nonlinear onset for a three-component quantum director coupled chirally along all cubic bond directions.

An independent issue is whether the tensor is allowed to become biaxial. Sonnet, Virga and Durand obtained a tricritical point in a classical two-order-tensor mean-field model with dielectric shape dispersion~\cite{sonnet2003dielectric}. Allender and Longa classified the phase diagrams, including tricritical behavior, of a sixth-order Landau--de Gennes expansion for a symmetric traceless tensor~\cite{allender2008biaxial}. More recently, Oropesa, Nascimento and Vieira found multicritical structures in a diluted discrete-orientation lattice-gas model~\cite{oropesa2022lattice}, and De Matteis, Giglio and Moro derived exact equations of state and tricritical behavior for a discrete biaxial mean-field model~\cite{dematteis2024integrability}. Debnath \textit{et al.}\ reported Monte Carlo evidence for uniaxial--biaxial tricriticality in a classical nearest-neighbor lattice model~\cite{debnath2025biaxial}. These classical models establish biaxial tricriticality without quantum kinetic energy or the present chiral helix. The question addressed here is more specific: how does relaxation of a uniform axial component modify a rotating transverse instability when its coefficients are calculated from a quantum rotor?

Here we analyze that three-direction quantum model in a biaxial single-helix product-state family. The principal results are an analytical optimization of the helix axis and pitch, a numerical energy-crossing line, and an exact local Landau criterion for the change in onset. Allowing the uniform axial tensor component to respond independently of the rotating transverse component is essential. The calculation is a variational benchmark, rather than an unrestricted quantum phase diagram. This qualification is particularly important at strong chirality: classical continuum cholesteric theories already permit competing blue-phase textures~\cite{wright1989crystalline}, and a single helix does not test their analogues in the present lattice model.

\section{Quantum director model}\label{sec:model}
Let $\n_i$ be a unit director at site $i$ of a simple cubic lattice with spacing $a$. We choose scalar wavefunctions on the director configuration space, represented by even functions on the sphere, $\psi(-\n)=\psi(\n)$. The local angular momenta are therefore $\ell=0,2,4,\ldots$. With $\hbar=1$ and each positive-direction nearest-neighbor bond counted once, the Hamiltonian is
\begin{align}
H&=\frac U2\sum_i\Lop_i^2-J\sum_{i,\mu}(\n_i\cdot\n_{i+\mu})^2-D\sum_{i,\mu}C_{i\mu},\label{eq:H}\\
C_{i\mu}&=(\n_i\cdot\n_{i+\mu})(\n_i\times\n_{i+\mu})\cdot\mathbf e_\mu,\qquad \mu=x,y,z.\label{eq:C}
\end{align}
We take $U,J>0$, write $u=U/J$ and $d=D/J$, and use dimensionless energies per site $e=E/(NJ)$. The kinetic levels are $U\ell(\ell+1)/2$: the singlet has zero kinetic energy and the first allowed multiplet has $\ell=2$ and gap $3U$. The physical traceless tensor is
\begin{equation}
q_i=\n_i\n_i^{\mathsf T}-\frac13I,\qquad (\n_i\cdot\n_j)^2=q_i:q_j+\frac13.\label{eq:q}
\end{equation}
Here $A:B=\operatorname{Tr}(A^{\mathsf T}B)$. Reversing either director leaves both interactions invariant. The real coordinate potential and quadratic kinetic term preserve time reversal; nonzero $D$ explicitly selects handedness and ties orientational rotations to the cubic bond directions.

The aligning term is proportional to the second Legendre polynomial, $(\n_i\cdot\n_j)^2=[2P_2(\n_i\cdot\n_j)+1]/3$, and is therefore the classical Lebwohl--Lasher interaction up to its coupling normalization and an additive constant~\cite{lebwohl1972nematic}. At $D=0$, the full quantum Hamiltonian has the quadrupolar structure of Eq.~(70) in Ref.~\cite{imambekov2003spin}. The even-$\ell$ choice is consistent with the even-occupancy rotor sector in spinor-boson constructions~\cite{demler2002spinor,barnett2010rotors}; here it defines the local model rather than imposing a fixed microscopic atom number.

The chiral pair term is motivated by de Castilho's earlier classical recursive-lattice study~\cite{decastilho2026modulated}. That work uses a finite-angle rotated-tensor interaction and a single oriented recursive direction. Equation~\eqref{eq:H} introduces quantum kinetic energy and chiral bonds in all three cubic directions, defining a related quantum model whose equilibrium properties require a separate analysis. In keeping with the distinction between effective chiral interactions and molecular chirality~\cite{harris1999chirality}, $D$ is treated here as a phenomenological coupling; its relation to molecular handedness would depend on a microscopic interaction model. Our focus is the ordering behavior of this Hamiltonian within the stated variational family. A connection to a specific material remains a question for future work.

\section{Biaxial single-helix reduction}\label{sec:helix}
Choose a local principal-axis frame whose third axis is the unit helix axis $\vaxis$. Parameterize the mean tensor by
\begin{equation}
\avg{q}=\operatorname{diag}\left(\frac{-z+b}{2},\frac{-z-b}{2},z\right),\qquad
z=\avg{n_z^2-\tfrac13},\quad b=\avg{n_x^2-n_y^2}.\label{eq:zb}
\end{equation}
The component labels in Eq.~\eqref{eq:zb} refer to this rotating frame, not fixed cubic axes. Exchanging the transverse axes lets us take $b\geq0$. Positivity of $\avg{\n\n^{\mathsf T}}$ requires $-1/3\leq z\leq2/3$ and $|b|\leq2/3-z$. These bounds constrain physical moments; auxiliary fields introduced below need not obey them away from self-consistency.

For a normalized, real local wavefunction invariant under principal-axis reflections, consider
\begin{equation}
|\Psi\rangle=\bigotimes_{\rvec}
\exp[-i(\avec\cdot\rvec/a)\vaxis\cdot\Lop]\,|\psi\rangle.\label{eq:ansatz}
\end{equation}
This state retains local angular fluctuations but factorizes sites. Neighboring tensors differ by a rotation $\alpha_\mu$; their axial and transverse components give
\begin{align}
\avg{q_i}:\avg{q_{i+\mu}}&=\frac32z^2+\frac12b^2\cos(2\alpha_\mu),\label{eq:bondq}\\
\avg{C_{i\mu}}&=\frac12b^2v_\mu\sin(2\alpha_\mu).\label{eq:bondc}
\end{align}
Consequently,
\begin{equation}
e=u\avg{\Lop^2/2}-1-\frac92z^2
-\frac{b^2}{2}\left[\sum_\mu\cos(2\alpha_\mu)+d\sum_\mu v_\mu\sin(2\alpha_\mu)\right].\label{eq:energygeneral}
\end{equation}
The constant $-1$ is the contribution of three bonds per site, each with constant aligning energy $-J/3$.

\subsection{Axis and pitch selection}
For $b\ne0$, optimizing the bracket in Eq.~\eqref{eq:energygeneral} is independent of $|\psi\rangle$. At fixed $\avec$, maximizing over $\vaxis$ gives $|d|(\sum_\mu\sin^2 2\alpha_\mu)^{1/2}$. Negative cosines can be replaced by positive ones without changing this norm. With $t=\sum_\mu\cos^2(2\alpha_\mu)$, two Cauchy--Schwarz inequalities imply
\begin{equation}
\sum_\mu\cos(2\alpha_\mu)+|d|\sqrt{3-t}
\leq\sqrt{3t}+|d|\sqrt{3-t}\leq3R,
\quad R=\sqrt{1+d^2/3}.\label{eq:bound}
\end{equation}
Both bounds are saturated with equal absolute components. Choosing principal twists,
\begin{equation}
|v_\mu|=\frac1{\sqrt3},\qquad
|\alpha_\mu|=\frac12\arctan\frac{|d|}{\sqrt3},\qquad
e[\psi]=u\avg{\Lop^2/2}-1-\frac92z^2-\frac32Rb^2.\label{eq:optimized}
\end{equation}
Thus the optimal axes are cubic body diagonals. For $d>0$, $\vaxis$ and $\avec$ may be chosen parallel; changing the sign of $d$ reverses the handedness. The dimensionless tensor satellite momenta are $\pm2\avec$, or physical wavevectors $\pm2\avec/a$. The conventional full-turn director pitch is $2\pi a/|\avec|$; the tensor repeats after half this length. At $b=0$ the helix is not physically defined. At $d=0$ the twist vanishes and axis selection is degenerate.

The pitch is independent of $u$ within Eq.~\eqref{eq:ansatz}. This follows from the factorized interaction and rigid spatial rotation, not a general protection against correlation effects. In the localized classical limit, $z\to-1/3$ and $b\to1$, the energy tends to $-3(1+R)/2$, giving a useful normalization check. Neither the bound nor this limit establishes optimality among unrestricted textures.

\subsection{Local self-consistency and variational energy}\label{sec:self}
Introduce $Z=n_z^2-1/3$ and $B=n_x^2-n_y^2$, and let $\epsilon_0$ be the lowest eigenvalue of the dimensionless one-rotor operator
\begin{equation}
h_{\rm loc}=u\Lop^2/2-9zZ-3RbB.\label{eq:hloc}
\end{equation}
The auxiliary functional
\begin{equation}
F(z,b)=\epsilon_0(u,z,b;R)+\frac92z^2+\frac32Rb^2-1\label{eq:F}
\end{equation}
has the same global minimum as Eq.~\eqref{eq:optimized}. Indeed, for any local state with moments $z_0,b_0$, the expression before minimizing over that state is its energy plus $(9/2)(z-z_0)^2+(3R/2)(b-b_0)^2$. Minimization over both fields and the state therefore reproduces the product-state variational problem.

Hellmann--Feynman differentiation, the energy-derivative relation underlying direct force calculations~\cite{feynman1939forces}, gives
\begin{equation}
\partial_zF=9(z-\avg Z_0),\qquad
\partial_bF=3R(b-\avg B_0),\label{eq:stationary}
\end{equation}
so stationary fields equal physical moments. Away from stationarity, $F$ is not the constrained energy at fixed moments. The actual energy of the ground state of $h_{\rm loc}$ is
\begin{equation}
e_0=F-\frac92(z-z_0)^2-\frac32R(b-b_0)^2.\label{eq:actual}
\end{equation}
The singlet has $z=b=0$ and $e=-1$. We determine first-order coexistence by solving the two equations in Eq.~\eqref{eq:stationary} together with $F=-1$ at nonzero $b$, rather than identifying a fixed-point instability with a transition.

\section{Nonlinear ordering within the helical family}\label{sec:results}
\begin{figure}[tbp]
\centering\includegraphics[width=0.94\linewidth]{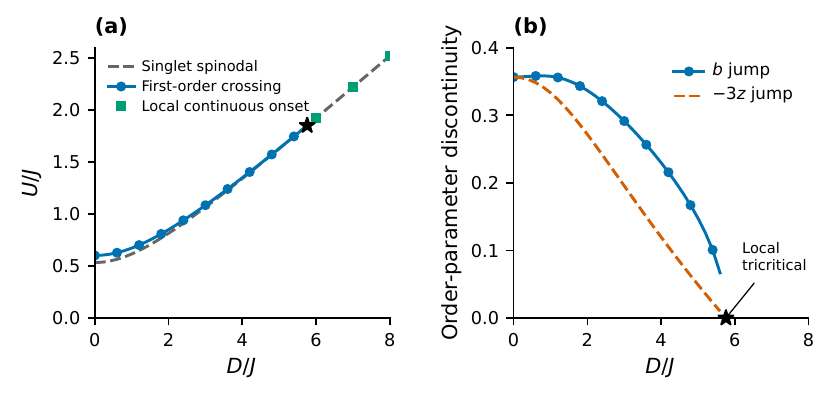}
\caption{Nonlinear energy crossings and local onset in the single-helix product-state family. (a) The first-order crossing preempts the singlet spinodal. Squares at $d=6,7,8$ denote the analytical local continuous-onset criterion, not an unrestricted phase boundary. (b) Discontinuities of the transverse and axial amplitudes. Circles use $\lmax=12$; lines connect calculated points. The star is the exact local tricritical criterion of Sec.~\ref{sec:landau}. Cutoff differences are smaller than the markers.}\label{fig:boundary}
\end{figure}

The computed first-order branch extends from $d=0$ through $d=5.6$. Its energy crossings lie above the singlet spinodal
\begin{equation}
\usp=\frac{8R}{15},\label{eq:spinodal}
\end{equation}
derived independently in Sec.~\ref{sec:landau}. Figure~\ref{fig:boundary} and Table~\ref{tab:boundary} compare these scales. At $d=1$, $\uc=0.6723382725$ and $\usp=0.6158402871$, a separation of about $9.17\%$ relative to the spinodal. The transverse amplitude jumps by $0.3577549557$. Hence an ordered variational state becomes favorable while the singlet remains locally stable. At $d=5.6$, the separation is only $5.16\times10^{-5}$ in $u$, but the jump $b=0.0668152$ is still numerically resolved.

\begin{table}[tbp]
\centering
\begin{tabular}{rrrrrl}
\toprule
$d$ & $\uc$ or $\usp$ & $\usp$ & $\Delta b$ & $-3\Delta z$ & Criterion\\
\midrule
0 & 0.601370 & 0.533333 & 0.356497 & 0.356497 & crossing\\
1 & 0.672338 & 0.615840 & 0.357755 & 0.333389 & crossing\\
3 & 1.08498 & 1.06667 & 0.291469 & 0.195692 & crossing\\
5 & 1.63057 & 1.62936 & 0.147894 & 0.0493600 & crossing\\
5.6 & 1.80500 & 1.80495 & 0.0668152 & 0.0100743 & crossing\\
6 & 1.92296 & 1.92296 & 0 & 0 & local onset\\
\bottomrule
\end{tabular}
\caption{Selected $\lmax=12$ results, rounded to six significant digits. The $d=0$ state is a uniform nematic. The zero jump at $d=6$ follows from the local Landau criterion; numerical nonlinear states also test this region.}\label{tab:boundary}
\end{table}

\subsection{Why the independent axial amplitude matters}
\begin{figure}[tbp]
\centering\includegraphics[width=0.94\linewidth]{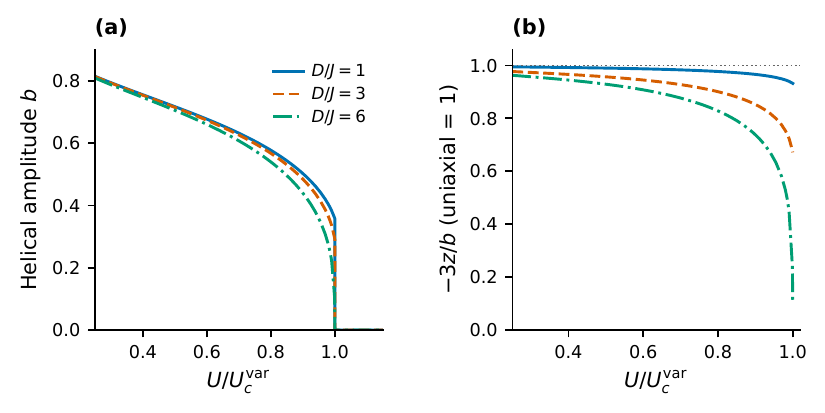}
\caption{Biaxiality of the optimized quantum helix. (a) Transverse amplitude for three chirality values. (b) Axial-to-transverse ratio; unity is the uniaxial constraint. Ratios are shown only where $b>0.005$. For $d=6$, the normalization $U_c^{\rm var}$ denotes the local onset $J\usp$. Lines connect saved minimizations; the calculation has no statistical sampling error.}\label{fig:order}
\end{figure}

A uniaxial tensor with its distinguished director in the rotating plane obeys $z=-b/3$. The optimized states need not satisfy this restriction. As shown in Fig.~\ref{fig:order}, the ratio $-3z/b$ increasingly departs from unity near onset when chirality increases. Near a continuous onset, the axial moment is secondary, $z=O(b^2)$, so this ratio tends to zero.

For comparison, restrict each wavefunction to axial symmetry about a director in the rotating plane and denote its scalar nematic order by $S$. Then $b=S$, $z=-S/3$, and the interaction energy is $-1-(1+3R)S^2/2$. This restricted problem is a rescaled nonchiral rotor, with
\begin{equation}
u_{\mathrm c}^{\mathrm{uni}}(R)=u_{\mathrm c}^{\mathrm{uni}}(1)\frac{1+3R}{4},\qquad
u_{\mathrm c}^{\mathrm{uni}}(1)=0.6013698848.\label{eq:uni}
\end{equation}
Its jump stays at $S=0.3564972601$. The biaxial family contains these wavefunctions and can lower their energy, so this simple rescaling misses the disappearance of the discontinuity. The additional physical mechanism is the independent uniform axial response, rather than the already established nonchiral first-order transition.

\subsection{Energy landscapes}
\begin{figure}[tbp]
\centering\includegraphics[width=0.94\linewidth]{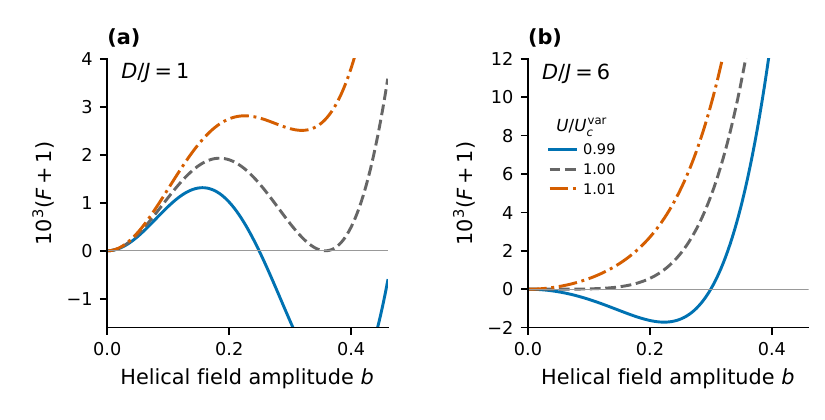}
\caption{Axial-minimized auxiliary landscapes near onset. Curves use $u/u_c=0.99,1,1.01$, with $u_c=\uc$ at $d=1$ and $u_c=\usp$ at $d=6$. The ordinate is the dimensionless quantity $10^3(F+1)$, with singlet reference $F=-1$ as in Eq.~\eqref{eq:F}. The panels use different vertical ranges.}\label{fig:landscape}
\end{figure}

Figure~\ref{fig:landscape} displays $F$ minimized over $z$ at fixed $b$. At $d=1$, coexistence has separated equal-depth minima at zero and finite transverse field. Moving $u$ across the crossing selects one minimum. At $d=6$, the sampled ordered minimum instead approaches zero. Because the fields equal moments only at stationarity, these curves are auxiliary landscapes; they are not inhomogeneous nucleation barriers.

\section{Exact local Landau criterion}\label{sec:landau}
The small-field expansion of Eq.~\eqref{eq:hloc} provides a calculation independent of nonlinear continuation. Put $h_z=9z$ and $h_b=3Rb$. At second order, isotropic singlet averages give $\avg{Z^2}=4/45$, $\avg{B^2}=4/15$ and $\avg{ZB}=0$. Since either quadrupole excites only the $\ell=2$ level,
\begin{equation}
\epsilon_0=-\frac{4h_z^2}{135u}-\frac{4h_b^2}{45u}+O(h^3).\label{eq:eps2}
\end{equation}
Thus the transverse quadratic coefficient vanishes at Eq.~\eqref{eq:spinodal}. This is the loss of stability of the product singlet, not an exact many-body excitation-gap closure.

To fourth weighted order, counting $z$ as order $b^2$, the auxiliary energy is
\begin{align}
F+1&=A z^2+a_2b^2+Czb^2+Qb^4+O_{\rm w}(6),\label{eq:weighted}\\
A&=\frac{3(15u-8)}{10u},\quad
a_2=\frac{R(15u-8R)}{10u},\quad
C=\frac{48R^2}{35u^2},\quad Q=\frac{624R^4}{7875u^3}.\label{eq:coeffs}
\end{align}
Here $O_{\rm w}(6)$ denotes terms of weighted order at least six. On the helical spinodal $A>0$ for $R>1$, so minimizing over the axial component yields
\begin{equation}
z=-\frac{C}{2A}b^2+O(b^4)
=-\frac{16R^2}{7u(15u-8)}b^2+O(b^4).\label{eq:secondary}
\end{equation}
Consequently,
\begin{align}
F_{\rm eff}+1&=a_2b^2+a_4b^4+a_6b^6+O(b^8),\label{eq:Feff}\\
a_4=Q-\frac{C^2}{4A}&=\frac{16R^4(1365u-2528)}{18375u^3(15u-8)},\label{eq:a4}\\
a_4(\usp)&=\frac{9R(91R-316)}{1568(R-1)}.\label{eq:a4sp}
\end{align}
The coupling $zb^2$ generates a negative quartic correction when the axial mode relaxes. It is the effect of the cubic tensor invariant on a transverse mode whose sign is interchangeable by an axis rotation. The role of cubic invariants and sixth-order stabilization is familiar from tensor Landau theory~\cite{allender2008biaxial}; unlike a phenomenological expansion, Eqs.~\eqref{eq:coeffs}--\eqref{eq:a4sp} fix these coefficients through the local quantum spectrum. Increasing $R$ changes the relative stiffness of the axial mode and the transverse instability.

Equation~\eqref{eq:a4sp} changes sign once for $R>1$. Exact Gaunt-matrix perturbation theory through sixth order, detailed in Appendix~\ref{app:series}, gives
\begin{align}
\Rtc&=\frac{316}{91},&
\dtc&=\frac{15\sqrt{1221}}{91}=5.759803915\ldots,\label{eq:tc1}\\
\utc&=\frac{2528}{1365}=1.852014652\ldots,&
a_{6,\mathrm{tc}}&=\frac{266701709}{36436400}=7.319650377\ldots>0.\label{eq:tc2}
\end{align}
This is an exact \emph{local} tricritical criterion for $F$: the quadratic and quartic coefficients vanish while the sixth-order term stabilizes small amplitudes. Below $\Rtc$, the negative quartic is consistent with the finite-amplitude crossings. Above it, the quartic supports a locally continuous onset. At fixed $R=\Rtc$, $b\propto(\utc-u)^{1/4}$ locally; for positive quartic, $b\propto(\usp-u)^{1/2}$. These are variational Landau exponents, not exact quantum critical exponents.

No extrapolation of the shrinking numerical jump is used to obtain Eqs.~\eqref{eq:tc1}--\eqref{eq:tc2}. Closed perturbative paths through degree six visit at most $\ell=6$, so the displayed coefficients require no angular-cutoff extrapolation. Independently constructed numerical spherical-quadrature matrices reproduce the exact field coefficients to $3.13\times10^{-17}$. At $b=0.01$, direct axial minimization at five $R$ values agrees with the sixth-order effective expansion to within $3.40\times10^{-14}$ in dimensionless energy. Axial elimination is singular at $R=1$, where the axial mode also softens; the nonchiral transition is instead obtained from the full nonlinear calculation. A local expansion cannot exclude a distant minimum, even within a larger variational family.

\section{Tensor scattering and induced chirality}\label{sec:observables}
The mean tensor has squared norm $3z^2/2+b^2/2$. Define the dimensionless-momentum tensor structure factor
\begin{equation}
S_q(\mathbf k)=\frac1N\sum_{ij}e^{i\mathbf k\cdot(\rvec_i-\rvec_j)/a}\avg{q_i:q_j}.\label{eq:Sq}
\end{equation}
For generic nonzero helix momentum, factorization and the Fourier decomposition of Eq.~\eqref{eq:zb} give three extensive weights,
\begin{equation}
\lim_{N\to\infty}\frac{S_q(0)}N=\frac32z^2,\qquad
\lim_{N\to\infty}\frac{S_q(\pm2\avec)}N=\frac14b^2.\label{eq:Bragg}
\end{equation}
The on-site identity $q_i:q_i=2/3$ gives a nonextensive background $2/3-3z^2/2-b^2/2$. At $d=0$ the momenta coincide and the weights must be added.

The chirality per positive-direction bond is
\begin{equation}
\overline C=\frac{db^2}{6R}=-\frac13\frac{\partial e}{\partial d},\label{eq:HF}
\end{equation}
where the derivative applies on a differentiable optimized branch. The factor $1/3$ counts the three bonds per site. While the product singlet has $\overline C=0$, the exact large-$u$ expansion already yields
\begin{equation}
\frac{E_0}{NJ}=-1-\frac{4+2d^2}{90u}+O(u^{-2}),\qquad
\overline C=\frac{2d}{135u}+O(u^{-2})\label{eq:strong}
\end{equation}
at fixed $d$. Appendix~\ref{app:strong} derives this result and connects it to the two-site benchmark. Local chirality is therefore an induced response to explicit $D$, not by itself an order parameter for a correlated cholesteric. Extensive tensor satellites distinguish spatial order from that response.

\section{Numerical implementation and convergence}\label{sec:numerics}
We expand the local wavefunction in real cosine harmonics with even $\ell$ and even nonnegative $m$. Cutoffs $\lmax=4,6,8,10,12$ contain $6,10,15,21,28$ such functions. A diagonal quadrupolar field has a positive, reflection-even untruncated ground state, motivating this reduction. We also compare with the complete even-$\ell$ space at finite cutoff. Matrix elements are obtained by directly projecting coordinate products onto harmonics. Multiplying projected director components would give an incorrect zero operator, because an individual component is odd under $\n\mapsto-\n$.

Gauss--Legendre polar quadrature uses $\lmax+4$ nodes, and the azimuthal grid uses $2\lmax+9$ uniform nodes. Refinement adds four polar and eight azimuthal nodes. Boundary continuation starts at $d=0$ and advances by $0.2$ to $5.6$ at each cutoff; a three-variable root solve enforces both stationarity equations and equal energies. Rows at $d=6,7,8$ use the analytical local continuous-onset criterion. Their zero energy and stationarity residuals are exact singlet identities, not measured residuals of nonzero-amplitude coexistence solves. Nonlinear state minimization uses six initial fields, BFGS optimization and root polishing; six representative parameter points are additionally compared with seeded differential evolution over a rectangle containing all physical moments. These checks support the energy selection but are not a proof of global uniqueness at every coupling.

Table~\ref{tab:cutoff} reports cutoff differences over the boundary grid. Other checks give a maximum quadrature-operator difference $8.86\times10^{-15}$, reduced/full-sector energy discrepancy $5.25\times10^{-14}$, and eigenvector residual $1.74\times10^{-13}$. Forty randomly rotated tensor contractions reproduce Eq.~\eqref{eq:energygeneral} to $4.45\times10^{-16}$. Twenty finite-difference gradient checks agree to $8.16\times10^{-9}$. Independent minimization agrees in energy to $2.04\times10^{-13}$ at the six comparison points, and the chirality derivative identity agrees to $1.40\times10^{-9}$ with step $2\times10^{-4}$ in $d$. These are dimensionless errors in the $J=1$ convention.

\begin{table}[tbp]
\centering
\begin{tabular}{crr}
\toprule
Cutoff refinement & $\max|\Delta\uc|$ & $\max|\Delta(\Delta b)|$\\
\midrule
$4\to6$ & $7.04048\times10^{-5}$ & $6.68760\times10^{-4}$\\
$6\to8$ & $7.40290\times10^{-8}$ & $1.09228\times10^{-6}$\\
$8\to10$ & $2.97522\times10^{-11}$ & $1.08152\times10^{-9}$\\
$10\to12$ & $3.46589\times10^{-12}$ & $1.15438\times10^{-9}$\\
\bottomrule
\end{tabular}
\caption{Maximum changes on refinement of the local angular cutoff. Root-solving precision dominates the final differences. The second amplitude difference compares the discontinuity across cutoffs. These deterministic numerical differences do not estimate product-state approximation error.}\label{tab:cutoff}
\end{table}

Boundary precision should be distinguished from precision deep in the ordered regime. Re-solving four crossings at $d=0,1,3,5.6$ with $\lmax=18$ changes $u_c$ by at most $2.93\times10^{-12}$ relative to $\lmax=12$. In contrast, re-evaluating the local ground states at all 476 saved field pairs with $\lmax=18$ changes their physical energies by up to $2.02\times10^{-8}J$ and either tensor moment by up to $1.86\times10^{-8}$. This full-grid test holds the auxiliary fields fixed; it is not a new nonlinear minimization of every state. These differences are below the graphical resolution of Fig.~\ref{fig:order}.

Additional $\lmax=18$ checks find positive ordered-state Hessians at all 29 first-order crossings, with smallest eigenvalue $1.14\times10^{-3}$. Seeded global searches resolve no lower minimum within the two-field functional at those crossings, or on and $0.1\%$ above the local spinodal for $d=\dtc,5.8,6,7,8$. Energy differences there are at the $10^{-13}$ level. Tiny finite amplitudes returned exactly on the flat spinodal are therefore not evidence of a jump. An independent 55-digit direct diagonalization, using Gaunt matrices rather than the production quadrature and perturbation recursion, gives $a_{6,\mathrm{tc}}=7.3196503765$ by small-field extrapolation, within $5.77\times10^{-10}$ of Eq.~\eqref{eq:tc2}.

The implementation fixes one numerical thread. The production seed is $20260919$; the additional minimum searches use seeds 719 and 720. The production environment uses Python 3.11.16, NumPy 2.4.6 and SciPy 1.17.1; exact algebra uses SymPy 1.14.0, and high-precision diagonalization uses mpmath. A fresh production run reproduces the three saved numerical CSV files byte for byte. No Monte Carlo sampling or statistical tests enter this calculation. Local basis convergence controls angular resolution but cannot restore intersite correlations or competing spatial textures.

\section{Discussion and conclusions}
The biaxial helical calculation separates three questions: which modulation is preferred within the ansatz, when the singlet loses local stability, and when a finite-amplitude state becomes energetically favorable. The first admits an exact axis-and-pitch optimization; the second gives $\usp=8R/15$; the third requires nonlinear energy comparison. Their separation is explicit at $d=1$, where the energy crossing precedes the singlet instability. Relaxation of the uniform axial tensor produces the negative quartic correction responsible for the weak-onset first-order side, and exact perturbation theory identifies its local tricritical termination.

The scope of this result is narrower than a many-body phase diagram. The variational energy bounds the exact ground-state energy from above, but its crossing coupling does not bound the exact transition: both ordered and disordered states can gain correlation energy. Equation~\eqref{eq:strong} demonstrates such a gain in the disordered regime. The contrast between symmetry-broken mean-field states and singlet many-body states is already central to quantum-rotor descriptions of spinor condensates~\cite{barnett2010rotors,kawaguchi2012spinor}. Our calculation addresses local angular fluctuations while leaving intersite correlations for a subsequent comparison.

Spatially, the ansatz excludes conical tensors, multiple wavevectors and varying amplitudes. These omissions are concrete in light of classical blue-phase theory. Grebel, Hornreich and Shtrikman showed that higher spatial harmonics alter the candidate blue-phase structures and their free energies~\cite{grebel1984harmonics}. Alexander and Yeomans demonstrated that allowing distinct elastic constants and a variable pitch can substantially change their stability regions~\cite{alexander2006blue}. Henrich \textit{et al.}\ studied domain growth in a tensor-field simulation, finding different growing structures depending on chirality~\cite{henrich2010domain}; this dynamical result is not an equilibrium energy comparison for our Hamiltonian. Together with the continuum review~\cite{wright1989crystalline}, these studies motivate spatially unrestricted tests rather than identify a competing phase of Eq.~\eqref{eq:H}.

Recent classical studies sharpen this comparison without supplying a benchmark for the present Hamiltonian. Dilution and intrinsic biaxiality generate multicritical structures in the lattice-gas mean-field model of Ref.~\cite{oropesa2022lattice}, while the exact equations of state in Ref.~\cite{dematteis2024integrability} solve a different discrete mean-field model. The short-range simulations of Ref.~\cite{debnath2025biaxial} support a classical uniaxial--biaxial tricritical point but also report a substantial shift of the triple-point location from mean-field predictions. Qualitative agreement on phase topology consequently does not fix quantitative transition coordinates, either in those systems or here.

The specific advance relative to nonchiral quantum-rotor work~\cite{imambekov2003spin,gregor2006nematic}, classical recursive-lattice cholesteric studies~\cite{nascimento2019modulated,decastilho2026modulated} and planar quantum chiral models~\cite{whitsitt2018chiral} is a nonlinear three-bond helical calculation with independently relaxing tensor amplitudes and explicit energy comparisons. Relative to classical biaxial mean-field and Landau theories~\cite{sonnet2003dielectric,allender2008biaxial}, it supplies a quantum-rotor determination of the coefficients and an exact local chirality-dependent tricritical criterion. It does not establish a new universality class or a microscopic realization.

The next decisive comparisons are product states with multiple symmetry-related modulation directions, conical tensors and varying amplitudes, followed by intersite-correlated states of the same Hamiltonian. Correlated continuous-variable variational states have been used for two-dimensional planar-rotor dynamics~\cite{medvidovic2023rotors}; this is a methodological pointer, not an equilibrium benchmark for three-component directors. The energies, pitch, Bragg weights and perturbative coefficients given here provide quantitative benchmarks for those future calculations.

\section*{Data, code and computational assistance}
The accompanying reproducibility materials contain full-precision numerical tables, rotor and perturbation solvers, plotting scripts and checking instructions. The study comprises 160 boundary entries, 476 optimized states and 906 landscape points; it also retains earlier Gaussian and two-site benchmarks. Astra assisted with algebra, code development, interpretation and manuscript preparation. Qwen 3.8 27B was used for revision. All numerical results reported here derive from executed calculations and consistency checks. The scientific interpretation and described results are solely the responsibility of the author.

\appendix
\section{Exact local perturbation expansion}\label{app:series}
Use $H_0=\Lop^2/2$, $V=-h_zZ-h_bB$ and intermediate normalization $\avg{00|\psi}=1$. Define $\psi_{00}=|00\rangle$ and require higher-order coefficients to be orthogonal to it. For a multi-index $\nu=(p,q)$, let
\begin{align}
w_{pq}&=-Z\psi_{p-1,q}-B\psi_{p,q-1},\qquad c_{pq}=\avg{00|w_{pq}},\label{eq:rec1}\\
\psi_{pq}&=H_{0,\perp}^{-1}\left[-w_{pq}
+\sum_{\substack{0<r+s<p+q\\r\leq p,\ s\leq q}}c_{rs}\psi_{p-r,q-s}\right]_{\perp}.\label{eq:rec2}
\end{align}
Terms with negative indices vanish. The inverse acts only on excited states, with eigenvalues $2/[\ell(\ell+1)]$. Restoring $u$ gives
\begin{equation}
\epsilon_0=\sum_{p,q}c_{pq}\frac{h_z^ph_b^q}{u^{p+q-1}}.\label{eq:series}
\end{equation}
Exact operator matrices follow from $Z=(2/3)\sqrt{4\pi/5}\,Y_{20}$, $B=\sqrt{8\pi/15}(Y_{22}+Y_{2,-2})$ and
\begin{equation}
\avg{\ell m|Y_{2k}|\ell' m'}=(-1)^m
\sqrt{\frac{5(2\ell+1)(2\ell'+1)}{4\pi}}
\begin{pmatrix}\ell&2&\ell'\\0&0&0\end{pmatrix}
\begin{pmatrix}\ell&2&\ell'\\-m&k&m'\end{pmatrix}.\label{eq:gaunt}
\end{equation}
Each quadrupole vertex changes $\ell$ by at most two. A closed six-vertex path starting and ending at zero cannot reach $\ell>6$. This establishes the finite angular content required for the exact coefficients in Table~\ref{tab:coefficients}.

\begin{table}[tbp]
\centering
\begin{tabular}{rrr}
\toprule
$p$ & $q$ & $c_{pq}$\\
\midrule
0 & 2 & $-4/45$\\
2 & 0 & $-4/135$\\
1 & 2 & $16/945$\\
3 & 0 & $-16/8505$\\
0 & 4 & $208/212625$\\
2 & 2 & $416/637875$\\
1 & 4 & $-1472/1403325$\\
0 & 6 & $-165248/20523628125$\\
\bottomrule
\end{tabular}
\caption{Exact field coefficients needed through effective order $b^6$ after $z=O(b^2)$. Higher-weight terms of the full degree-six polynomial are retained in the machine-readable results.}\label{tab:coefficients}
\end{table}

Writing $z=s_2b^2+s_4b^4+\cdots$, the unknown $s_4$ cancels from the sixth-order energy because $2As_2+C=0$. The remaining terms are $b^6$, $zb^4$, $z^2b^2$ and $z^3$. On the spinodal their sum yields
\begin{equation}
a_6(\usp)=-\frac{27R\left(442813R^3-17810814R^2+31365264R-16410388\right)}{87895808(R-1)^3}.\label{eq:a6sp}
\end{equation}
Evaluating Eq.~\eqref{eq:a6sp} at $R=316/91$ gives the positive rational value in Eq.~\eqref{eq:tc2}.

\section{Large-\texorpdfstring{$u$}{u} correlation energy and the dimer benchmark}\label{app:strong}
For two independent singlet rotors define $X=(\n_i\cdot\n_j)^2-1/3$. Isotropic angular integration gives
\begin{equation}
\avg{X^2}=\frac4{45},\qquad \avg{C^2}=\frac2{45},\qquad \avg{XC}=0.\label{eq:variances}
\end{equation}
Acting on the singlet product, either $X$ or $C$ creates two $\ell=2$ excitations, costing $6U$. Second-order perturbation theory for one bond therefore gives
\begin{equation}
\frac{E_{\rm pair}}J=-\frac13-\frac{4+2d^2}{270u}+O(u^{-2}).\label{eq:pair}
\end{equation}
Distinct-bond terms vanish at this order because at least one endpoint is left with an unmatched quadrupolar excitation. Multiplying the correction by three bonds per site gives Eq.~\eqref{eq:strong}; differentiating the pair energy gives the same leading chirality per bond.

The saved two-site diagonalization provides a finite-cluster check. At $d=1,u=8,\lmax=6$, it gives $E_{\rm pair}/J=-0.336123922746$ and $\avg C=0.001862844074$, compared with the leading predictions $-0.336111111111$ and $0.001851851852$. The differences reflect higher perturbative orders, not statistical uncertainty. Refining $\lmax=4$ to $6$ changes this energy by less than $10^{-13}J$. These dimer results demonstrate an induced chiral response without bulk order; they do not locate a lattice transition. Likewise, Eq.~\eqref{eq:strong} is controlled only when $u$ is large relative to both interaction scales and cannot be extrapolated as a correction at the variational crossing.

\begingroup
\small
\setlength{\bibsep}{3pt}
\bibliographystyle{unsrtnat}
\bibliography{Bibliography/arxiv_references}
\endgroup
\end{document}